\documentclass[aps,prb,reprint,superscriptaddress,floatfix,balancelastpage,longbibliography]{revtex4-2}

\usepackage{amsmath}
\usepackage{mathptmx}
\usepackage{graphicx}
\usepackage{fancyhdr}
\usepackage{ifthen}
\usepackage{multirow}
\usepackage{footmisc}
\usepackage{array}
\usepackage{bm}
\usepackage{indentfirst}
\usepackage{lipsum}

\makeatletter
\renewcommand\section{\@startsection{section}{1}{\z@}%
	{-1.0\baselineskip}{0.5\baselineskip}%
	{\normalfont\bfseries}}   
\renewcommand\subsection{\@startsection{subsection}{2}{\z@}%
	{-1.0\baselineskip}{0.5\baselineskip}%
	{\normalfont\bfseries}}   
\makeatother

\DeclareSymbolFont{myletters}{OML}{ztmcm}{m}{it}
\DeclareMathSymbol{\uplambda}{\mathord}{myletters}{"15}

\usepackage{hyperref}
\usepackage{xcolor}
\hypersetup{
	colorlinks,
	linkcolor = blue,
	citecolor = blue,
	urlcolor = blue
}

\newcounter{aq}
\definecolor{darkgreen}{RGB}{0, 128, 0}

\begin{document}
	
	\title{Strong Impact of Interfacial Bonding on Thermal Transport across Si/GaN Heterointerfaces}

	\author{Yuwen Zhang}
	\affiliation{\mbox{Eastern Institute for Advanced Study, Eastern Institute of Technology, Ningbo 315200, China}}
	\affiliation{\mbox{School of Physical Sciences, University of Science and Technology of China, Hefei 230000, China}}
	
	\author{Zhipeng Tang}
	\affiliation{\mbox{Eastern Institute for Advanced Study, Eastern Institute of Technology, Ningbo 315200, China}}	
	\affiliation{\mbox{School of Physical Sciences, University of Science and Technology of China, Hefei 230000, China}}
	

	\author{Tao Ouyang}
	\affiliation{School of Physics and Optoelectronics, Xiangtan University, Xiangtan 411105, China}
	
	\author{Wu Li}
	\thanks{Contact author: \href{mailto:wu.li.phys2011@gmail.com}{wu.li.phys2011@gmail.com}}
	\affiliation{\mbox{Eastern Institute for Advanced Study, Eastern Institute of Technology, Ningbo 315200, China}}
	\affiliation{Institute for Advanced Study, Shenzhen University, Shenzhen 518060, China}

	\begin{abstract}
	Understanding the microscopic mechanisms of thermal transport across Si/GaN heterointerfaces is critical to the development of high-performance and reliable Si-based GaN electronic devices. Here, we systematically investigate the interfacial thermal conductance (ITC) of Si/GaN heterostructures with different interface configurations using a neuroevolution machine learning potential in conjunction with nonequilibrium molecular dynamics simulations. The results show that interfacial bonding type plays the dominant role in determining the ITC. Si--N-bonded interfaces exhibit substantially higher ITC, ranging from 456 to 670~$\mathrm{MW\,m^{-2}K^{-1}}$, compared with 272--387~$\mathrm{MW\,m^{-2}K^{-1}}$ for Si--Ga-bonded interfaces, with a 73\% higher maximum value. By comparison, the effects of polarity and surface orientation are comparatively modest.  The superior ITC of Si--N-bonded interfaces originates from stronger low-frequency phonon transmission and stronger interfacial bonding. We further examine the influence of interlayers and find that,  in contrast to the GaN/SiC interface, neither an amorphous interlayer nor an AlN buffer layer improves the effective ITC of the pristine Si/GaN interface over the investigated thickness range. The amorphous interlayer progressively suppresses ITC with increasing thickness through disorder-induced scattering, whereas the AlN buffer layer reduces ITC primarily through the serial thermal resistances of the Si/AlN and AlN/GaN interfaces. These results provide atomistic insight into interfacial heat transport in Si/GaN heterostructures and offer useful guidance for thermal-interface design in Si-based GaN devices.

	\end{abstract}
	\maketitle
	\thispagestyle{fancy}
	\lhead{\ifthenelse{\value{page}=1}{}{\thepage\ of \pageref{LastPage}}}
	\rhead{\ifthenelse{\value{page}=1}{}{\small\leftmark}}
	\fancyhead[C]{\ifthenelse{\value{page}=1}{}{}}
	\renewcommand{\headrulewidth}{0.8pt}
	\renewcommand{\footrulewidth}{0.0pt}
	\begin{figure*}[!t] 
	\centering
	\includegraphics[width=0.8\linewidth]{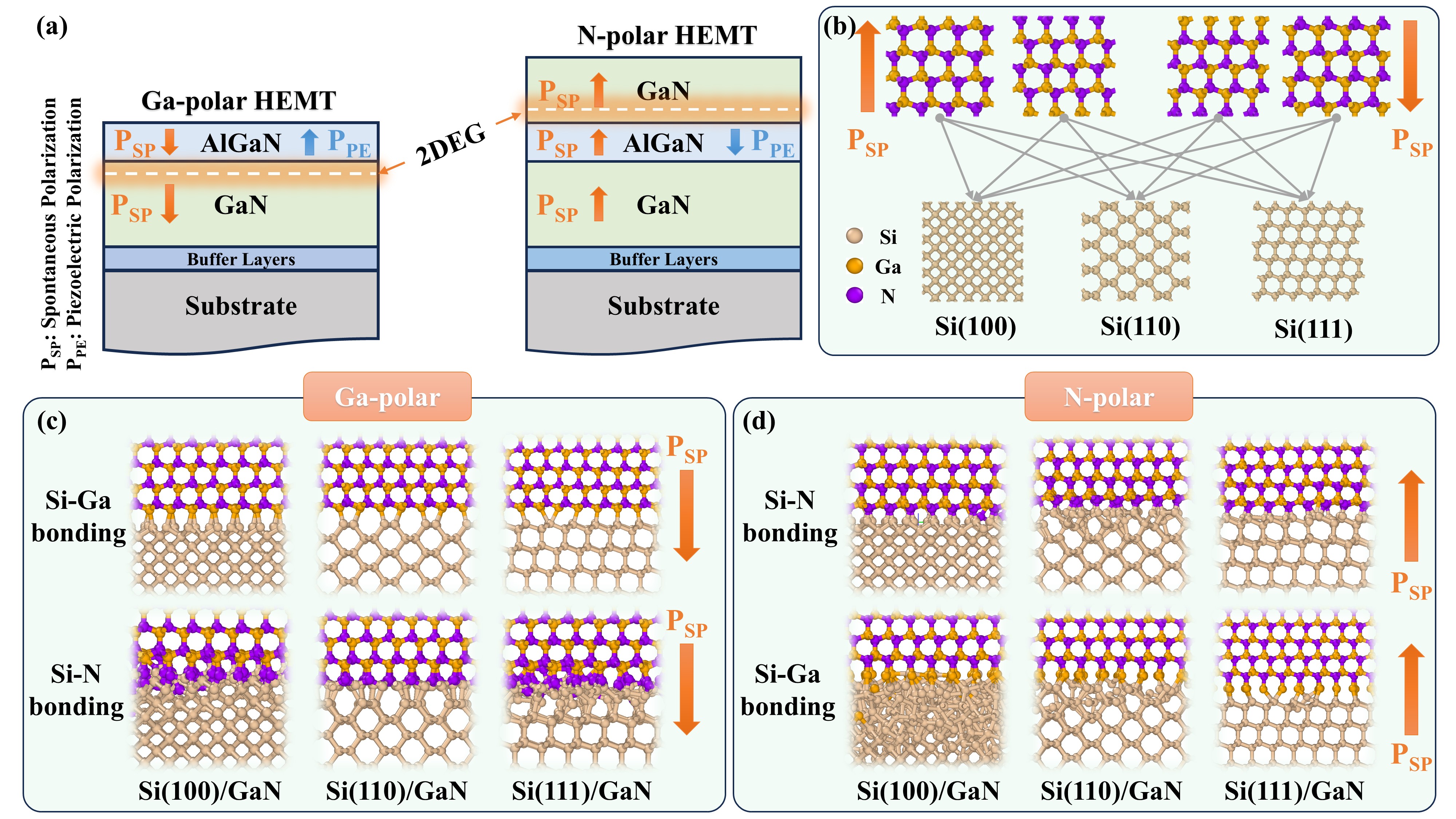}
	\caption{Schematic illustration of Ga-polar and N-polar HEMT structures and the corresponding Si/GaN interface models. 
		(a) Ga-polar and N-polar HEMT schematics showing the directions of spontaneous polarization  and piezoelectric polarization, together with the location of the 2DEG at the AlGaN/GaN interface.
		(b) Bonding schemes of GaN with Si(100), Si(110), and Si(111) substrates. 
		(c) Si/GaN interfacial configurations for the Ga-polar HEMT with Si–Ga and Si–N interfacial bonding.
		(d) Si/GaN interfacial configurations for the N-polar HEMT with Si–N and Si–Ga interfacial bonding.}
	\label{fgr:fig-1}
\end{figure*}
	
	\section{Introduction}

Gallium nitride (GaN) has emerged as one of the most important wide-bandgap semiconductors for next-generation power and radio-frequency electronics owing to its large bandgap, high breakdown field, and high carrier mobility.\cite{1,2776,2775,2085,2774,2317} However, as device architectures continue to evolve toward higher power density, higher operating frequency, and smaller feature size, the dissipation of localized heat becomes increasingly challenging. The rapid accumulation of heat at the micro- and nanoscale gives rise to severe self-heating, which markedly elevates the junction temperature and subsequently compromises device performance and reliability through reduced carrier mobility, threshold-voltage drift, and accelerated degradation.\cite{2035,RN2823,2} Consequently, thermal management has become a major bottleneck for further improving the performance and lifetime of GaN devices. In this context, a fundamental understanding of thermal transport across heterointerfaces in GaN-based structures is of central importance for efficient heat dissipation and thermal design optimization.

Among various GaN-based platforms, GaN-on-Si technology is especially attractive because silicon substrates offer low cost, large wafer size, and strong compatibility with mature semiconductor manufacturing.\cite{2029,2028,2,3} 
 Nevertheless, the Si/GaN heterosystem is challenged by a substantial lattice mismatch ($\sim 17\%$) and a large difference in thermal expansion coefficient ($\sim 54\%$), which readily lead to interfacial imperfections such as amorphous layers, dislocations, and other non-ideal structural features.\cite{2029,2028} These interfacial characteristics can significantly influence thermal transport across the interface. For example, experimental studies have shown that the interfacial thermal conductance (ITC) of Si/GaN spans a remarkably broad range, from about $14$ to $263\, \mathrm{ MW\,m^{-2}K^{-1}}$,\cite{2673,2085} depending on growth conditions and the use of intermediate layers such as aluminum nitride (AlN). 
 
 Although these experimental techniques, including time-domain thermoreflectance and the $3\omega$ method, can provide relatively reliable measurements of the effective ITC, they cannot quantitatively resolve the respective effects of interfacial bonding chemistry, local atomic disorder, buffer-layer thickness, and structural quality, nor can they directly reveal the atomistic mechanisms underlying interfacial heat transfer.\cite{2008,5495}
In comparison, molecular dynamics simulations provide an effective route for probing nanoscale energy transfer and have thus become an important tool for investigating the microscopic physics of interfacial thermal transport, particularly for structurally complex interfaces involving roughness, reconstruction, and amorphous interlayers.\cite{2045, 2840, 2008}  
However, their predictive capability depends critically on the fidelity of the underlying interatomic potential.\cite{2085,2740} For chemically and structurally complex heterointerfaces such as Si/GaN, which involve multiple atomic species and diverse bonding environments, conventional empirical potentials often fail to provide a quantitatively reliable description of interfacial bonding characteristics and mechanical response. 

In recent years, machine-learning potentials, including neuroevolution potentials\cite{1385,1253,1255}  and deep neural-network potentials,\cite{143001} have emerged as a powerful alternative by retaining near first-principles accuracy while enabling large-scale and long-timescale atomistic simulations. These developments open a promising route for quantitatively studying heat transport across complex semiconductor heterointerfaces. 
This approach has been successfully applied to III-nitride and related systems, such as GaN/AlN, GaN/Diamond, and AlN/Diamond, where it has provided systematic insights into how alloy composition and interfacial insertion layers affect thermal conductance.\cite{2797,2838,2652,2803,2394} 
However, for the Si/GaN system, which holds considerable promise for semiconductor heterogeneous integration, 
the microscopic mechanism of its ITC remains insufficiently understood.
In particular, it is still unclear how the ITC is jointly influenced by intrinsic factors, such as interface polarity, crystallographic orientation, and bonding type, as well as by non-ideal structural features, including amorphous interlayers and AlN buffer layers. Therefore, establishing these structure--transport relationships is a prerequisite for the rational thermal interface design of Si-based GaN devices.

In this work, we combine a high-fidelity neuroevolution machine-learning potential with nonequilibrium molecular dynamics (NEMD) simulations to systematically investigate thermal transport across Si/GaN heterointerfaces. We examine the effects of Si surface orientation [$\left(100\right)$, $\left(110\right)$, and $\left(111\right)$], interfacial bonding type (Si--N versus Si--Ga), and device polarity (Ga-polar versus N-polar) on the ITC, and identify the dominant role of interfacial chemical bonding. We further explore the influence of amorphous interlayers and AlN buffer layers on the thermal conductance of Si/GaN interfaces. This work provides an atomistic understanding of heat transport across Si/GaN heterointerfaces and offers theoretical guidance for thermal interface engineering and thermal management optimization in Si-based GaN devices.

	\section{Computational Methodology}
\subsection{Interatomic Potential}

The atomistic interactions in this work were described using a previously developed\cite{5601} neuroevolution machine-learning potential (NEP) for the Al--Ga--N--Si--C chemical space. In our previous study\cite{5601}, this potential was extensively validated against first-principles calculations and available experimental data, and was shown to reliably reproduce key properties governing phonon-mediated heat transport, including equilibrium structures, interatomic forces, lattice dynamics, elastic response, and ITC in nitride/semiconductor heterostructures. It therefore provides a reliable basis for quantitatively investigating ITC in the Si/GaN heterostructures considered in the present work.

	\begin{figure*}[t!]
	\centering
	\includegraphics[width=1.0\linewidth]{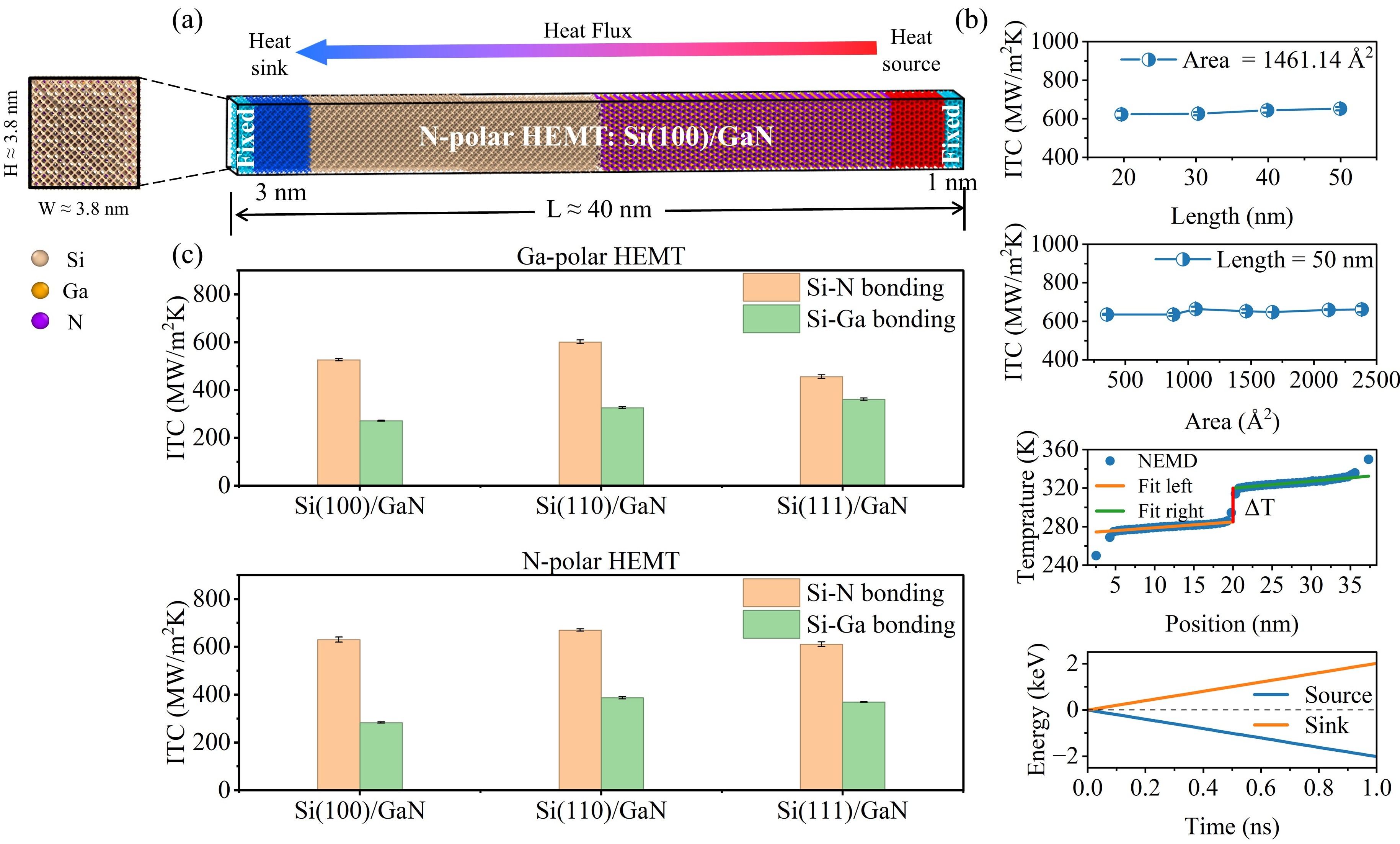}
	\caption{NEMD calculations of ITC for Si/GaN interfaces in Ga-polar and N-polar HEMTs.
		(a) Schematic illustration of the NEMD model used to calculate the ITC, exemplified by the N-polar HEMT Si(100)/GaN interface.
		(b) Convergence tests of the calculated ITC with respect to the simulation length and cross-sectional area for the N-polar HEMT Si(100)/GaN interface. For this interface, the steady-state temperature profile and the cumulative energy exchange between the heat source and heat sink are also shown for the converged simulation cell.
		(c) Calculated ITC of Ga-polar and N-polar HEMTs for different Si surface orientations and interfacial bonding configurations.}
	\label{fgr:fig-2}
	\end{figure*}

\subsection{Calculation of Interfacial Thermal Conductance via Nonequilibrium Molecular Dynamics}

Interfacial thermal transport was investigated using NEMD simulations as implemented in the GPUMD package.\cite{1385,RN5504} The atomic models of the Si/GaN interfaces considered in this work are shown in Fig.~\ref{fgr:fig-1}, and a representative NEMD simulation setup is displayed in Fig.~\ref{fgr:fig-2}(a). For each Si/GaN interface, the simulation cell was constructed by joining crystalline Si and GaN slabs along the transport direction, with the interfacial atomic arrangement determined by the Si surface orientation, HEMT polarity, and interfacial bonding type. Periodic boundary conditions were applied in the in-plane directions, while fixed boundary regions were imposed at the two ends of the transport direction.

After structural relaxation and thermal equilibration at 300~K, a heat source and a heat sink were applied near the two ends of the simulation cell to generate a steady heat flux across the interface. Once the steady state was reached, the temperature profile was obtained by spatially binning the simulation domain along the transport direction. The ITC was then extracted from\cite{1385,RN5504}
\begin{equation}
	G = \frac{J}{\Delta T},
\end{equation}
where $J$ is the steady-state heat flux and $\Delta T$ is the temperature drop across the interface obtained from linear fitting of the temperature profiles on the two sides of the interface.

The heat flux is given by\cite{1385,RN5504}
\begin{equation}
	J = \frac{Q}{S},
\end{equation}
where $Q$ is the time-averaged energy transfer rate imposed by the heat source/sink and $S$ is the cross-sectional area of the simulation cell. 

\subsection{Spectral Decomposition of Interfacial Thermal Conductance}

To reveal the frequency-dependent contributions to interfacial heat transport, spectral decomposition of the ITC was carried out within the GPUMD framework.\cite{1385,RN5504,1640} In this approach, the spectral heat transport is analyzed on the basis of the virial--velocity correlation function, which characterizes the coupling between atomic virial and velocity fluctuations. The corresponding time correlation function can be written as\cite{1385,RN5504,1640}
\begin{equation}
	\mathbf{K}(t) = \sum_{i}\left\langle \mathbf{W}_i(0)\cdot\mathbf{v}_i(t)\right\rangle ,
\end{equation}
where $\mathbf{W}_i$ and $\mathbf{v}_i$ are the virial and velocity of atom $i$, respectively, and $\langle \cdots \rangle$ denotes the ensemble average. By Fourier transforming this correlation function into the frequency domain, one obtains the spectral heat current contribution associated with each vibrational frequency,

\begin{equation}
	\tilde{\mathbf{K}}(\omega) = \int_{-\infty}^{\infty} \mathbf{K}(t)\,e^{i\omega t}\,dt .
\end{equation}
The frequency-resolved ITC is then defined as
\begin{equation}
	G(\omega) = \frac{2\,\tilde{\mathbf{K}}(\omega)}{V\,\Delta T},
\end{equation}
where $S$ is the cross-sectional area of the simulation cell and $\Delta T$ is the temperature drop across the interface. The total ITC can therefore be recovered by integrating $G(\omega)$ over frequency,
\begin{equation}
	G = \int_{0}^{\infty}\frac{d\omega}{2\pi}\,G(\omega).
\end{equation}

The spectral conductance analysis provides direct insight into which vibrational frequency ranges dominate heat transfer across different Si/GaN interfaces and how these contributions are modified by interfacial bonding and intermediate layers.

	\section{Results and Discussion}
	\subsection{Interfacial Thermal Conductance across Si/GaN Interfaces}
	
	As shown in Fig.~\ref{fgr:fig-1}(a), GaN-based high electron mobility transistors (HEMTs) can be classified into Ga-polar and N-polar structures,\cite{2847,2037} corresponding to the Ga-terminated $(0001)$ and N-terminated $(000\bar{1})$ directions of wurtzite GaN, respectively. In conventional Ga-polar HEMTs, the AlGaN barrier is grown on top of the GaN channel, and the two-dimensional electron gas (2DEG) forms on the GaN side of the AlGaN/GaN heterointerface. By contrast, in N-polar HEMTs, the polarity reversal leads to an inverted layer sequence and a correspondingly shifted 2DEG position. Based on these two device architectures, Si/GaN interface models were constructed by directly bonding GaN to three low-index Si surfaces, namely Si(100), Si(110), and Si(111), while considering both Si--N and Si--Ga interfacial bonding. This gives a total of twelve distinct interface models, allowing a systematic assessment of the effects of HEMT polarity, Si surface orientation, and interfacial bonding chemistry on interfacial thermal transport.

	Figure~\ref{fgr:fig-2}(a) presents the representative NEMD setup for the N-polar Si(100)/GaN interface, and the corresponding convergence tests are summarized in Fig.~\ref{fgr:fig-2}(b). The clear temperature discontinuity at the interface, together with the symmetric cumulative energy exchange between the heat source and sink, indicates that a nonequilibrium steady state was established and that the extracted ITC values are reliable.
	The calculated ITC values for all twelve Si/GaN interface configurations are summarized in Fig.~\ref{fgr:fig-2}(c). In all cases, the Si--N-bonded interfaces exhibit much higher ITC than the corresponding Si--Ga-bonded interfaces. In the Ga-polar structures, the ITC of the Si--N-bonded interfaces ranges from 456 to 601~$\mathrm{MW\, m^{-2}K^{-1}}$, whereas that of the Si--Ga-bonded interfaces is only 272--361~$\mathrm{MW\, m^{-2}K^{-1}}$. Similarly, in the N-polar structures, the Si--N-bonded interfaces yield 611--670~$\mathrm{MW\, m^{-2}K^{-1}}$, substantially higher than the 283--387~$\mathrm{MW\, m^{-2}K^{-1}}$ obtained for the Si--Ga-bonded interfaces. For a given bonding type, the N-polar interfaces generally show somewhat higher ITC than the corresponding Ga-polar ones, whereas the variation among Si(100), Si(110), and Si(111) remains moderate. Among the three Si surface orientations, Si(110)/GaN gives the highest ITC for the Si--N-bonded interfaces in both polarities, reaching 601 and 670~$\mathrm{MW\, m^{-2}K^{-1}}$ for the Ga-polar and N-polar cases, respectively. These results indicate that interfacial bonding chemistry plays the dominant role in determining heat transfer across Si/GaN interfaces, while the effects of polarity and surface orientation are comparatively modest.

	\begin{figure}[!t] 
	\centering
	\includegraphics[width=1\linewidth]{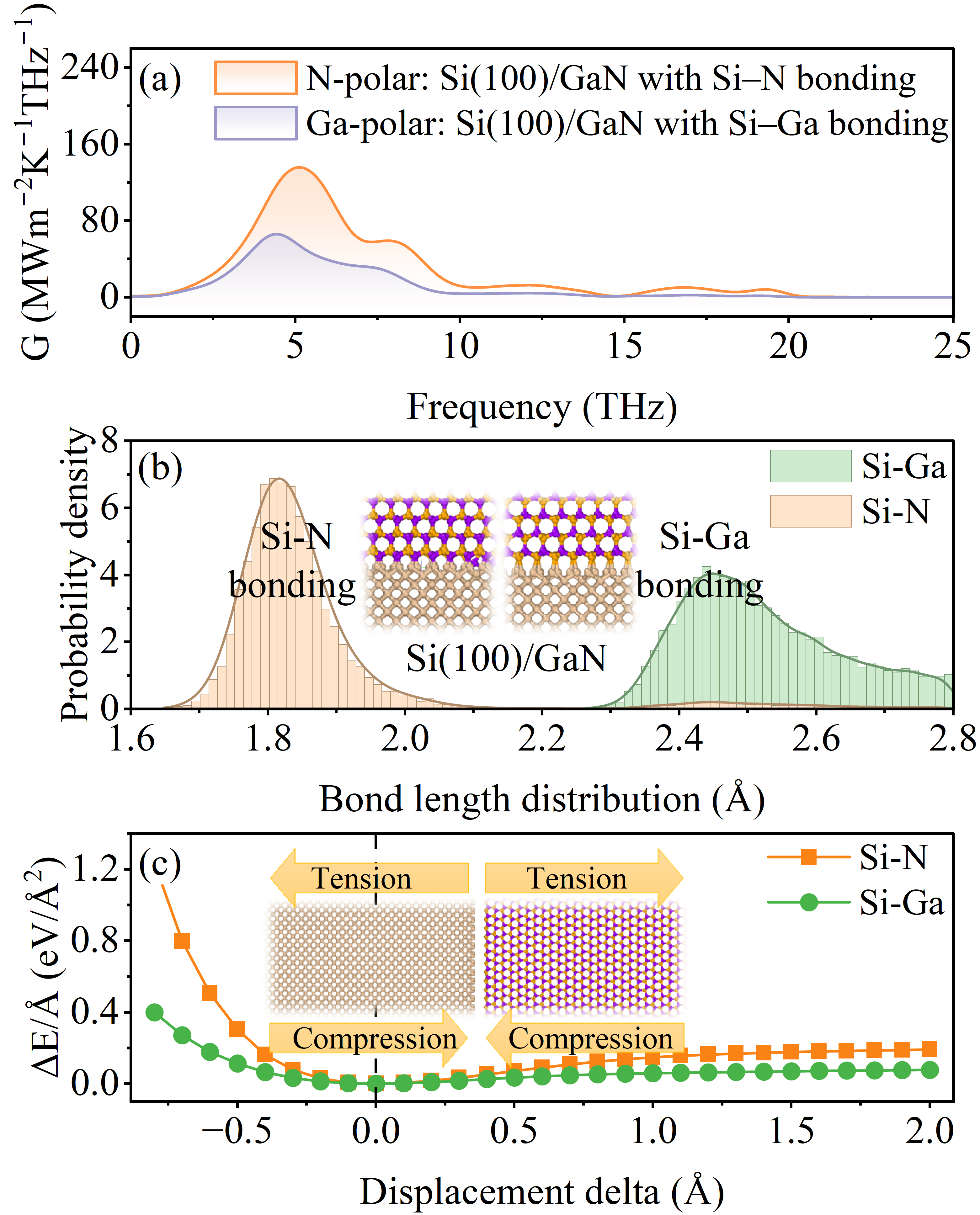} 
	\caption{Frequency-resolved ITC and interfacial bonding characteristics of Si(100)/GaN interfaces.
		(a) Frequency-resolved ITC for the N-polar Si(100)/GaN interface with Si–N bonding and the Ga-polar Si(100)/GaN interface with Si–Ga bonding.
		(b) Interfacial bond-length distributions for the Si–N- and Si–Ga-bonded interfaces.
		(c) Separation-energy curves of the two interfaces under tension and compression. The shorter Si–N bonds and the larger separation energy indicate stronger interfacial bonding than in the Si–Ga-bonded interface.} 
	\label{fgr:fig-3}
\end{figure}

\begin{figure*}[t!] 
	\centering
	\includegraphics[width=0.7\linewidth]{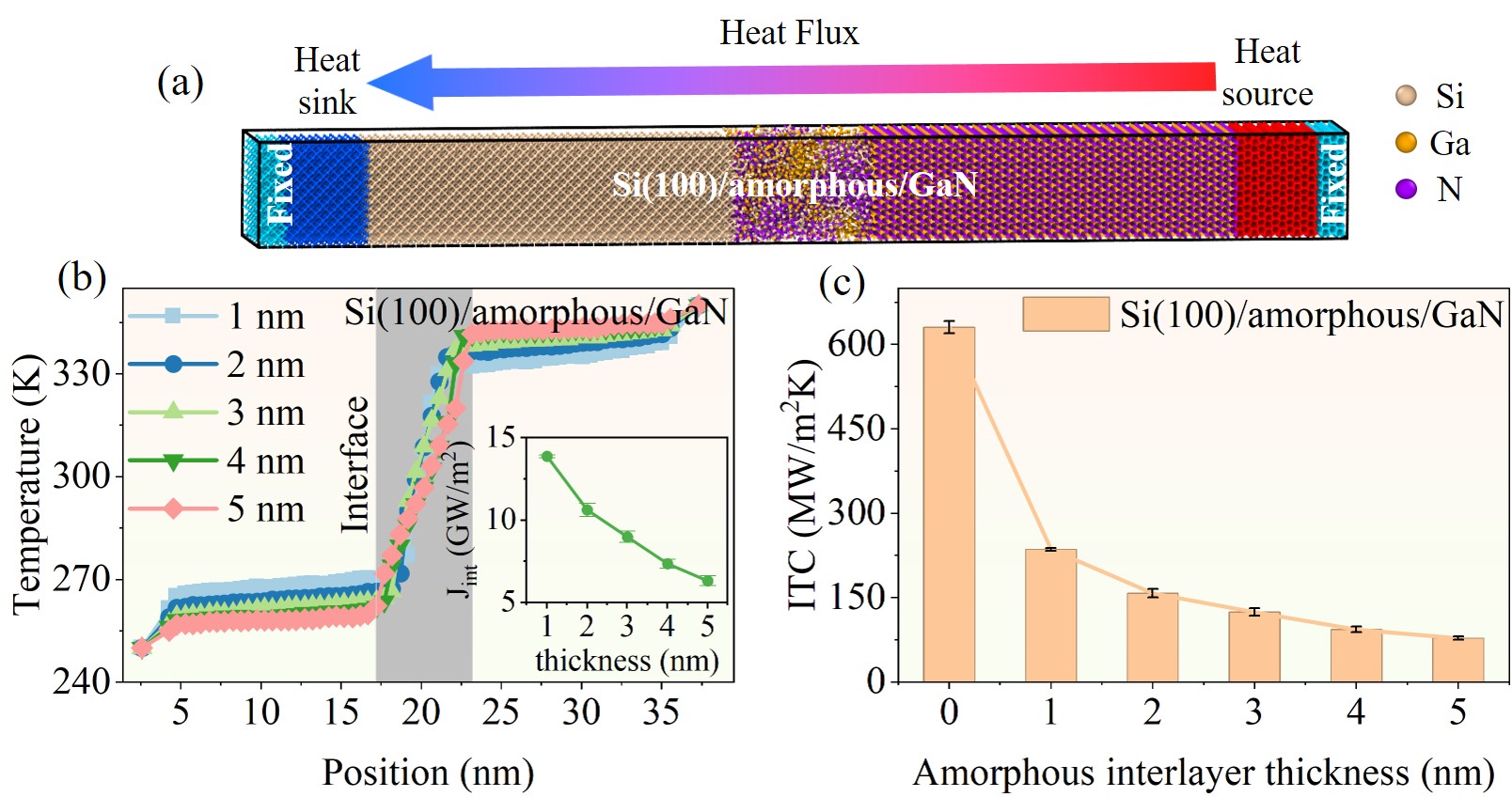}
	\caption{Effect of an amorphous interlayer on the ITC of the Si(100)/GaN interface. (a) NEMD simulation model of the Si(100)/amorphous/GaN heterostructure.
		(b) Steady-state temperature profiles for Si(100)/amorphous/GaN interfaces with different amorphous-interlayer thicknesses, with the inset showing the corresponding interfacial heat flux as a function of amorphous-layer thickness.
		(c) ITC as a function of amorphous-interlayer thickness, where 0 nm denotes the pristine N-polar Si(100)/GaN interface with Si–N bonding. Each value is averaged over three independent NEMD simulations, and error bars indicate the standard error.
	}
	
	\label{fgr:fig-4}
\end{figure*}

\begin{figure*}[t!] 
	\centering
	\includegraphics[width=0.8\linewidth]{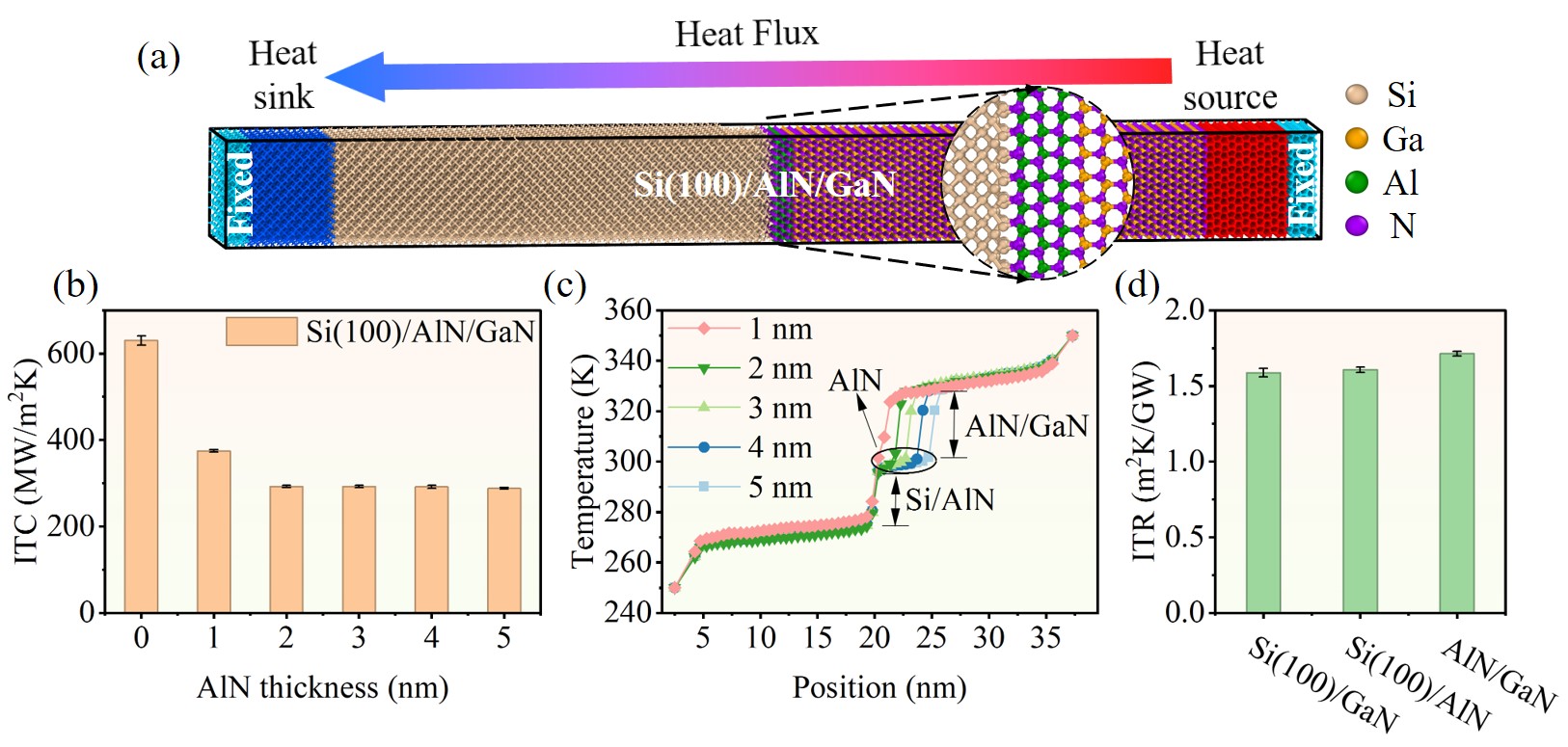}
	\caption{ Effect of an AlN buffer layer on the ITC of the Si(100)/GaN interface.
		(a) NEMD simulation model of the Si(100)/AlN/GaN heterostructure.
		(b) The ITC as a function of AlN-layer thickness, where 0 nm denotes the pristine N-polar Si(100)/GaN interface with Si–N bonding and without an AlN buffer layer.
		(c) Steady-state temperature profiles for Si(100)/AlN/GaN heterostructures with different AlN thicknesses.
		(d) Interfacial thermal resistance of the pristine N-polar Si(100)/GaN interface with Si–N bonding, together with those of the Si(100)/AlN and AlN/GaN interfaces.
	}
	
	\label{fgr:fig-5}
\end{figure*}
	
	\subsection{Microscopic Mechanism Governing ITC Variations}
	
	To gain microscopic insight into the higher ITC of Si--N-bonded interfaces, we compare two representative Si(100)/GaN interfaces: the N-polar interface with Si--N bonding and the Ga-polar interface with Si--Ga bonding. Figure~\ref{fgr:fig-3}(a) shows that the Si--N-bonded interface exhibits higher spectral thermal conductance over nearly the entire frequency range, with the enhancement being particularly pronounced below about 10~THz. This indicates that the higher ITC is mainly associated with more efficient transmission of low-frequency vibrational modes across the interface.
	
	The enhanced phonon transmission can be further understood from the interfacial bonding characteristics. As shown in Fig.~\ref{fgr:fig-3}(b), the Si--N bond-length distribution is centered around 1.8~\AA, substantially shorter than the approximately 2.5~\AA\ characteristic of Si--Ga bonds. Consistently, the separation-energy curves in Fig.~\ref{fgr:fig-3}(c) show a much steeper energy response for the Si--N-bonded interface under both tension and compression, indicating stronger interfacial bonding. Such stronger bonding provides more effective vibrational coupling across the interface, facilitating the transmission of low-frequency phonons and thereby giving rise to the higher ITC of the Si--N-bonded interface.

\subsection{Effects of Amorphous and AlN Interlayers on Interfacial Thermal Conductance}

	In practical Si-based GaN HEMT devices, the buried Si/GaN interface is often non-ideal.\cite{2836,2029} During growth or bonding, structural disorder may lead to the formation of an amorphous interfacial layer, while in epitaxial design an AlN buffer layer is frequently introduced to mitigate lattice and thermal stress mismatch and to improve the crystalline quality of the overlying GaN layer. \cite{2085,2039,2666,2088,2869}
Such interfacial modifications are known to strongly influence phonon transport. We therefore further investigate how an amorphous interlayer and an AlN buffer layer affect thermal transport across the N-polar Si(100)/GaN interface with Si--N bonding. 

As shown in Fig.~\ref{fgr:fig-4}, introducing an amorphous interlayer strongly suppresses interfacial heat transport. As its thickness increases from 1 to 5~nm, the temperature drop across the interfacial region increases and the heat flux decreases [Fig.~\ref{fgr:fig-4}(b)]. Correspondingly, the ITC drops from 630~$\mathrm{MW\,m^{-2}K^{-1}}$ for the pristine interface to 236~$\mathrm{MW\,m^{-2}K^{-1}}$ at 1~nm and 78~$\mathrm{MW\,m^{-2}K^{-1}}$ at 5~nm [Fig.~\ref{fgr:fig-4}(c)]. The continuous decrease with thickness indicates that the additional resistance associated with the disordered region dominates over any improvement in vibrational coupling. This behavior contrasts with that previously found for SiC/GaN, where an ultrathin amorphous interlayer can enhance thermal transport by improving vibrational coupling across the interface.\cite{5601} For the present Si--N-bonded Si/GaN interface, which already exhibits strong low-frequency spectral conductance [Fig.~\ref{fgr:fig-3}(a)], amorphization instead introduces additional phonon scattering and thermal resistance.

The AlN buffer layer exhibits a different thickness dependence [Fig.~\ref{fgr:fig-5}]. Inserting 1~nm of AlN reduces the ITC from 630 to 375~$\mathrm{MW\,m^{-2}K^{-1}}$, while further increasing the thickness produces only a modest change, with the ITC remaining close to 290~$\mathrm{MW\,m^{-2}K^{-1}}$ between 2 and 5~nm [Fig.~\ref{fgr:fig-5}(b)]. The corresponding temperature profiles show distinct temperature drops at the Si/AlN and AlN/GaN interfaces [Fig.~\ref{fgr:fig-5}(c)]. Consistently, Fig.~\ref{fgr:fig-5}(d) shows that the thermal resistance of the Si/AlN interface is already comparable to that of the pristine Si/GaN interface, while the AlN/GaN interface is slightly more resistive. Thus, AlN insertion replaces the original Si/GaN interface with two appreciable interfacial resistances in series, leading to a lower effective ITC. The weak thickness dependence above 2~nm further indicates that the overall resistance is governed primarily by these interfaces rather than by transport through the AlN layer itself.

These results highlight the strong interface dependence of interlayer engineering. In SiC/AlN/GaN, AlN can provide a lower-resistance thermal pathway than the direct SiC/GaN interface,\cite{5601} whereas the opposite occurs here. An interlayer is therefore beneficial only when the improvement in interfacial phonon coupling outweighs the additional resistance it introduces. For the Si--N-bonded Si/GaN interface considered here, neither amorphization nor AlN insertion satisfies this condition over the investigated thickness range, and the directly bonded crystalline interface retains the highest ITC.
	
	\section{Conclusions}

In this work, we systematically investigated interfacial thermal transport across Si/GaN heterostructures relevant to Ga-polar and N-polar HEMTs by combining a neuroevolution machine-learning potential with NEMD  simulations. By considering three low-index Si surface orientations together with Si--N and Si--Ga interfacial bonding configurations, we clarified how polarity, surface orientation, bonding chemistry, and interfacial non-ideality affect heat transfer across Si/GaN interfaces.
The results show that interfacial bonding chemistry is the dominant factor governing the ITC. For all examined interfaces, Si--N bonding yields substantially higher conductance than Si--Ga bonding, whereas the effects of HEMT polarity and Si surface orientation are comparatively modest. Among all structures considered here, the highest conductance is obtained for the N-polar Si--N-bonded Si(110)/GaN interface, reaching 670~$\mathrm{MW\,m^{-2}K^{-1}}$. Microscopic analysis further reveals that the superior heat-transfer capability of Si--N-bonded interfaces originates from stronger low-frequency spectral conductance, shorter bond length, and stronger interfacial bonding strength.
We further show that interfacial non-idealities can significantly suppress thermal transport. Inserting an amorphous interlayer reduces the effective ITC from 630~$\mathrm{MW\,m^{-2}K^{-1}}$ for the pristine interface to 236~$\mathrm{MW\,m^{-2}K^{-1}}$ at 1~nm and 78~$\mathrm{MW\,m^{-2}K^{-1}}$ at 5~nm, due to strong disorder-induced phonon scattering and the additional resistance of the disordered region. By contrast, an AlN buffer layer decreases the conductance from 630 to 375~$\mathrm{MW\,m^{-2}K^{-1}}$ at 1~nm and then leads to an approximately thickness-independent plateau around 290~$\mathrm{MW\,m^{-2}K^{-1}}$, reflecting the dominant role of the serial thermal resistances of the Si/AlN and AlN/GaN interfaces. Therefore, within the thickness range considered here, neither an amorphous interlayer nor an AlN buffer layer improves interfacial heat transfer, and the directly bonded crystalline Si--N interface remains the most favorable configuration.

Overall, this work clarifies the microscopic origin of interfacial thermal-transport variations in Si/GaN heterostructures and highlights the critical importance of interfacial bonding chemistry and structural quality. The present results provide useful design guidance for constructing high-thermal-conductance Si/GaN interfaces and for improving thermal management in Si-based GaN power and radio-frequency devices. 
		
	\section*{Acknowledgments}
	We acknowledge support from the National Key R\&D Program of China (2024YFA1409800), the National Natural Science Foundation of China (NSFC) (Grant Nos. 12574268, 12174261, and 12604079), the GuangDong Basic and Applied Basic Research Foundation(Grant No.2023A1515010365).
	
	\section*{Author Declarations}
	\subsection*{Conflict of Interest}
	The authors have no conflicts to disclose.
	\subsection*{Author Contributions}	
	\textbf{Yuwen Zhang:} Writing - original draft, Investigation, Data curation, Visualization.
	\textbf{Zhipeng Tang:}  Investigation, Data curation, Visualization.
	\textbf{Tao Ouyang:} Resources, Software.
	\textbf{Wu Li:} Writing- review $\&$ editing, Conceptualization, Funding acquisition.
	\section*{Data Availability}
	The data that support the findings of this study are available from the corresponding author upon reasonable request.

	\bibliography{reference}
	
\end{document}